\documentclass[aps,prd,showpacs,onecolumn,twoside]{revtex4-2}
\usepackage{amssymb}
\usepackage{mathrsfs}
\usepackage{amsfonts}
\usepackage{epstopdf}
\usepackage{bm,color,bbm}
\usepackage{amsmath}
\usepackage{graphicx}
\usepackage{natbib}
\usepackage[hidelinks]{hyperref}
\usepackage{caption}
\usepackage{subcaption}

\usepackage{fancyhdr}
\providecommand{\U}[1]{\protect\rule{.1in}{.1in}}

\begin{document}
\title{\textbf{ From the Geometric Formulation of the Schr\"{o}dinger Equation to the
Curvature of Quantum Evolutions}}
\author{\textbf{Carlo Cafaro}$^{1}$ and \textbf{James Schneeloch}$^{2}$}
\affiliation{$^{1}$University at Albany-SUNY, Albany, NY 12222, USA}
\affiliation{$^{2}$Air Force Research Laboratory, Information Directorate, Rome, New York,
13441, USA}

\begin{abstract}
We investigate the geometric structure of quantum evolution for two-level
systems using the Bloch-sphere representation. By decomposing the acceleration
of the Bloch vector into tangential, geodesic-normal, and surface-normal
components, we determine the geodesic curvature of the resulting dynamical
trajectory on the Bloch sphere. We then demonstrate that this geometrically
defined curvature coincides with the curvature of quantum evolution obtained
directly from the Schr\"{o}dinger equation, without reference to a particular
geometric representation. This equivalence establishes a direct correspondence
between the geometry of the Bloch-sphere trajectory and the intrinsic
curvature associated with quantum dynamics, providing a unified geometric and
dynamical description of curvature in two-level quantum evolution.

\end{abstract}

\maketitle

\thispagestyle{fancy}

\section{Introduction}

In differential geometry, the classical Frenet-Serret apparatus characterizes
the local geometry of space curves in three-dimensional Euclidean space via
invariants such as curvature and torsion \cite{parker77}. Classical mechanics
utilizes these coefficients to describe particle trajectories; for example,
the cylindrical helix motion of a spin-$1/2$ charged particle in a magnetic
field. Since curvature depends on velocity and acceleration, its temporal rate
of change relates to the jerk (time-derivative of acceleration), as explored
for electrons in homogeneous magnetic fields \cite{consa18}. In geometric
quantum mechanics, Brody introduced quantum trajectory curvature to study
parameter estimation, generalizing statistical manifold curvature
\cite{brody96}. Laba and Tkachuk defined curvature and torsion for pure-state
quantum evolutions under time-independent Hamiltonians \cite{laba17}, showing
curvature measures deviation from geodesics on the Bloch sphere, while torsion
measures deviation from the instantaneous plane of evolution
\cite{laba17,gnatenko22,gnatenko25}. Extending these ideas developed within
geometric quantum physics, Alsing and Cafaro proposed a quantum Frenet-Serret
apparatus for trajectories in projective Hilbert space traced by unitarily
evolving states under stationary and nonstationary Hamiltonians
\cite{alsing24A, alsing24B,cafaropra25}. Within this framework, the curvature
coefficient of a quantum evolution is given by the squared magnitude of the
covariant derivative of the state vector's tangent vector. Specifically, this
coefficient measures the bending of the quantum curve traced by a
parallel-transported pure state undergoing unitary evolution under a
nonstationary Hamiltonian. Although broadly applicable to finite-dimensional
unitarily evolving quantum systems, the formal and abstract construction of
the curvature coefficient obscures its underlying physical intuition.
Moreover, calculating the time-dependent curvature coefficient remains
challenging across standard frameworks \cite{cafaropra25}. The projection
operator formalism encounters difficulties with reparameterization
reversibility \cite{alsing24B}, whereas statistical approaches relying on
expectation values demand the integration of the Schr\"{o}dinger equation
\cite{alsing24B}- and neither yields a straightforward geometric
interpretation. To overcome these limitations, a closed-form expression for
the curvature of single-qubit trajectories under an arbitrary nonstationary
Hamiltonian appeared in Ref. \cite{alsing24B}. This formulation expresses the
curvature entirely in terms of two geometrically transparent, real
three-dimensional vectors: the Bloch vector and the magnetic field vector.
Despite this compact representation, a clearer interpretation of the curvature
coefficient in qubit dynamics and its connection to classical differential
geometry remain elusive- a gap that this paper directly addresses.

\medskip

The 1957 construction introduced by Feynman, Vernon, and Hellwarth
\cite{feynman57} provides an important geometrical foundation for representing
the Schr\"{o}dinger dynamics of a two-level system as the motion of a vector
on a sphere. Although this construction is very close to the modern language
of the Bloch sphere, its original motivation was to develop a geometrical
description of two-level systems suitable for understanding resonance
phenomena and maser physics. Of particular relevance here, Feynman, Vernon,
and Hellwarth explicitly observed that, for magnetic interactions involving a
spin-$1/2$ system, their abstract three-dimensional \textquotedblleft%
$\mathbf{r}$-space\textquotedblright\ can be identified with ordinary physical space.

The curvature of a quantum evolution provides information about the geometry
of its trajectory that is not contained in its instantaneous speed alone.
While the speed characterizes how rapidly a quantum state traverses its state
space, the curvature describes how the direction of this motion changes along
the trajectory and therefore reflects how the state is steered by the
underlying Hamiltonian. For two-level systems, this geometric information can
be represented particularly transparently through the Feynman-Vernon-Hellwarth
three-dimensional representation. Establishing the equivalence between the
curvature defined in this representation and the corresponding intrinsic
curvature in projective Hilbert space would therefore show that the intuitive
three-dimensional description captures a genuine geometric property of the
quantum evolution.

\medskip

In this paper, we investigate two central questions:

\begin{enumerate}
\item[{[i]}] Can the three-dimensional real-vector representation of two-level
quantum dynamics be used to define a meaningful notion of curvature for the
quantum evolution?

\item[{[ii]}] If so, can the curvature obtained from the three-dimensional
real-vector representation be shown to coincide exactly with the intrinsic
curvature of the corresponding quantum trajectory in projective Hilbert space?
\end{enumerate}

\medskip

These questions are important because establishing such an equivalence would
provide a direct bridge between the intuitive three-dimensional representation
and the intrinsic geometry of quantum state space. It would demonstrate that
two seemingly different descriptions of two-level quantum dynamics encode the
same underlying geometric property, while providing a simpler and more
accessible framework for analyzing the curvature of quantum trajectories.

In this paper, we establish this equivalence by showing that the curvature
defined within the Feynman-Vernon-Hellwarth representation coincides exactly
with the corresponding curvature in projective Hilbert space as presented in
Refs. \cite{alsing24A, alsing24B,cafaropra25}. This result provides a
nontrivial geometric connection between the two descriptions and demonstrates
that the three-dimensional representation faithfully captures the relevant
geometric structure of the quantum evolution in qubit dynamics.

\medskip

The remainder of the paper is organized as follows. In Section II, we briefly
review the geometric representation of the Schr\"{o}dinger equation for
two-level systems, with particular emphasis on the roles of the Bloch vector
and the magnetic-field vector. In Section III, we decompose the acceleration
of the Bloch vector into three mutually orthogonal components: a tangential
component, directed along the instantaneous velocity; a geodesic-normal
component lying in the tangent plane of the surface, tangent to the Bloch
sphere and perpendicular to the direction of motion; and a surface-normal
component, perpendicular to the Bloch sphere. This decomposition allows us to
determine the geodesic curvature of the dynamical trajectory traced by the
Bloch vector on the Bloch sphere. In Section IV, we demonstrate that the
geodesic curvature introduced in Section III coincides with the existing
notion of curvature for quantum evolutions governed by the Schr\"{o}dinger
equation, which is defined independently of a geometric representation. In
Section V, we present our concluding remarks. Finally, further technical
details and supporting derivations are provided in Appendixes A and B.

\section{Geometric Formulation}

In Ref. \cite{feynman57}, Feynman and collaborators demonstrated that the
dynamics of a two-level quantum system subject to a time-dependent
perturbation can be represented geometrically in terms of two real
three-dimensional vectors: the unit Bloch vector $\mathbf{r}\left(  t\right)
$, which characterizes the state of the system, and the vector $\mathbf{\Omega
}\left(  t\right)  $, which specifies the perturbation. Specifically, consider
a two-level quantum system whose evolution is governed by the Schr\"{o}dinger
equation $i\hslash\partial_{t}\left\vert \psi\right\rangle =\left(
\mathrm{H}_{0}+V\right)  \left\vert \psi\right\rangle $, where $\mathrm{H}%
_{0}$ is the unperturbed Hamiltonian, $\mathrm{H}_{0}\overset{\text{def}%
}{=}(\hslash\omega_{0}/2)\sigma_{z}$, and $V=V(t)$ denotes a time-dependent
perturbation. The full Hamiltonian \textrm{H}$(t)\overset{\text{def}%
}{=}\mathrm{H}_{0}+V\left(  t\right)  $ can be rewritten as \textrm{H}%
$(t)\overset{\text{def}}{=}(\hslash/2)\mathbf{\Omega}\left(  t\right)
\cdot\mathbf{\boldsymbol{\sigma}}$, with $\mathbf{\boldsymbol{\sigma}%
}\overset{\text{def}}{\mathbf{\boldsymbol{=}}}\left(  \sigma_{x}\text{,
}\sigma_{y}\text{, }\sigma_{z}\right)  $ being the vector of Pauli matrices.
Suppose that $\left\vert \psi\right\rangle \overset{\text{def}}{=}a\left(
t\right)  \left\vert \psi_{a}\right\rangle +b(t)\left\vert \psi_{b}%
\right\rangle $, where $\left\{  \left\vert \psi_{a}\right\rangle \text{,
}\left\vert \psi_{b}\right\rangle \right\}  $ is an orthonormal basis of the
Hilbert space of single-qubit states and, $a\left(  t\right)  $ and $b(t)$
denote complex probability amplitudes fulfilling the normalization condition
$\left\vert a\left(  t\right)  \right\vert ^{2}+\left\vert b(t)\right\vert
^{2}=1$. The matrix representation of the Schr\"{o}dinger equation
$i\hslash\partial_{t}\left\vert \psi\right\rangle =\left(  \mathrm{H}%
_{0}+V\right)  \left\vert \psi\right\rangle $ is given by%
\begin{equation}
\left(
\begin{array}
[c]{c}%
i\hslash\frac{da}{dt}\\
i\hslash\frac{db}{dt}%
\end{array}
\right)  =\left(
\begin{array}
[c]{cc}%
\frac{\hslash\omega_{0}}{2}+V_{aa} & V_{ab}\\
V_{ba} & -\frac{\hslash\omega_{0}}{2}+V_{bb}%
\end{array}
\right)  \left(
\begin{array}
[c]{c}%
a\left(  t\right) \\
b\left(  t\right)
\end{array}
\right)  \text{,} \label{uno}%
\end{equation}
with $V_{ij}\left(  t\right)  \overset{\text{def}}{=}\left\langle \psi
_{i}\left\vert V\left(  t\right)  \right\vert \psi_{j}\right\rangle $,
$\left\langle \psi_{i}\left\vert \psi_{j}\right.  \right\rangle =\delta_{ij}$,
and $i$, $j\in\left\{  a\text{, }b\right\}  $. Remarkably, setting
$\rho\left(  t\right)  =\left\vert \psi\left(  t\right)  \right\rangle
\left\langle \psi\left(  t\right)  \right\vert =\left[  \mathbf{1}%
+\mathbf{r}\left(  t\right)  \cdot\mathbf{\boldsymbol{\sigma}}\right]  /2$
with $\mathbf{1}$ being the identity operator, Feynman and collaborators
showed that $i\hslash\partial_{t}\left\vert \psi\right\rangle =\left(
\mathrm{H}_{0}+V\right)  \left\vert \psi\right\rangle $ can be geometrically
recast as%
\begin{equation}
\mathbf{\dot{r}}=\mathbf{\Omega}\times\mathbf{r}\text{,} \label{dick}%
\end{equation}
with $\hslash=1$. In Eq. (\ref{dick}), $\mathbf{r}$ is the real
three-dimensional unit Bloch vector defined as%
\begin{equation}
\mathbf{r}\overset{\text{def}}{=}(ab^{\ast}+ba^{\ast}\text{, }i(ab^{\ast
}-ba^{\ast})\text{, }\left\vert a\right\vert ^{2}-\left\vert b\right\vert
^{2})\text{,} \label{r}%
\end{equation}
while $\mathbf{\Omega}$ is the perturbation vector given by,%
\begin{equation}
\mathbf{\Omega}\overset{\text{def}}{=}\left(  \frac{V_{ab}+V_{ba}}{\hslash
}\text{, }i\frac{V_{ab}-V_{ba}}{\hslash}\text{, }\omega_{0}+\frac
{V_{aa}-V_{bb}}{\hslash}\right)  \text{.}%
\end{equation}
The diagonal elements of $V$ describe energy shifts of the two basis states,
whereas the off-diagonal elements describe transitions between them.
Therefore, for many applications, the perturbation is taken to be
predominantly transverse to the quantization axis, in which case
$V_{aa}=V_{bb}=0$ in the chosen basis. More generally, when the diagonal
components of the perturbation are present but satisfy $\left\vert
V_{aa}\right\vert $, $\left\vert V_{bb}\right\vert \ll$ $\left(
\hslash/2\right)  \omega_{0}$, they provide only small corrections to the
dominant energy splitting and can often be neglected to a good approximation.
From Eq. (\ref{r}), one can explicitly verify that $\mathbf{r\cdot r=}1$, as a
direct consequence of the normalization condition $\left\vert a\left(
t\right)  \right\vert ^{2}+\left\vert b(t)\right\vert ^{2}=1$. Furthermore,
since the perturbation operator $V(t)$ is Hermitian, its matrix elements
satisfy $V_{aa}=V_{aa}^{\ast}$, $V_{ab}=V_{ba}^{\ast}$, $V_{ba}=V_{ab}^{\ast}%
$, and $V_{bb}=V_{bb}^{\ast}$. Having established this observation, we now
turn to the next section.

\section{Acceleration and Geodesic Curvature}

In this section, we decompose the acceleration of the Bloch vector into three
mutually orthogonal components: a tangential component parallel to the
instantaneous velocity; a geodesic-normal component lying in the tangent plane
of the Bloch sphere and orthogonal to the direction of motion; and a
surface-normal component perpendicular to the Bloch sphere. This decomposition
provides a natural geometric characterization of the dynamical trajectory and,
in particular, allows us to determine its geodesic curvature on the Bloch sphere.

Assume to have an Hamiltonian evolution specified by \textrm{H}$\left(
t\right)  =(\hslash/2)\mathbf{\Omega}\left(  t\right)  \cdot
\mathbf{\boldsymbol{\sigma}}$, with Bloch equation $\mathbf{\dot{r}%
=\Omega\times r}$, once setting $\hslash=1$. Clearly, $\mathbf{r=r}\left(
t\right)  $ with $\mathbf{r\cdot r=}1$ denotes here the Bloch vector of the
pure state $\left\vert \psi\left(  t\right)  \right\rangle $, where
$\rho\left(  t\right)  \overset{\text{def}}{=}\left\vert \psi\left(  t\right)
\right\rangle \left\langle \psi\left(  t\right)  \right\vert =(1/2)\left[
\mathbf{1+r}\left(  t\right)  \cdot\mathbf{\boldsymbol{\sigma}}\right]  $.
From $\mathbf{\dot{r}=\Omega\times r}$, we note that $\mathbf{\dot{r}%
=}d\mathbf{r/}dt$ is always orthogonal to $\mathbf{r}$. Therefore, it is
always tangent to the sphere. Let us calculate the acceleration vector
$\mathbf{a}\overset{\text{def}}{\mathbf{=}}d\mathbf{v/}dt$, where
$\mathbf{v=\dot{r}}$. We have,%
\begin{align}
\mathbf{a}  &  =\frac{d\mathbf{v}}{dt}=\frac{d\mathbf{\dot{r}}}{dt}%
=\frac{d\left(  \mathbf{\Omega\times r}\right)  }{dt}\nonumber\\
&  =\frac{d\mathbf{\Omega}}{dt}\mathbf{\times r+\Omega\times}\frac
{d\mathbf{r}}{dt}\nonumber\\
&  =\frac{d\mathbf{\Omega}}{dt}\mathbf{\times r+\Omega\times}\left(
\mathbf{\Omega\times r}\right) \nonumber\\
&  =\mathbf{\dot{\Omega}\times r+}\left[  \left(  \mathbf{\Omega\cdot
r}\right)  \mathbf{\Omega-}\left(  \mathbf{\Omega\cdot\Omega}\right)
\mathbf{r}\right]  \text{,} \label{q1}%
\end{align}
where, in the last step, we have used the vector triple-product identity
$\mathbf{a\times}\left(  \mathbf{b\times c}\right)  =\left(  \mathbf{a\cdot
c}\right)  \mathbf{b}-\left(  \mathbf{a\cdot b}\right)  \mathbf{c}$
\cite{boas} with $\mathbf{a=b=\Omega}$ and $\mathbf{c=r}$. Since
$\mathbf{\Omega\cdot\Omega=}\left\Vert \mathbf{\Omega}\right\Vert ^{2}$, Eq.
(\ref{q1}) yields%
\begin{equation}
\mathbf{a=\dot{\Omega}\times r+}\left(  \mathbf{\Omega\cdot r}\right)
\mathbf{\Omega-}\left\Vert \mathbf{\Omega}\right\Vert ^{2}\mathbf{r}\text{.}
\label{q2}%
\end{equation}
At this point, we seek to decompose the acceleration vector $\mathbf{a}$ in
Eq. (\ref{q2}) with respect to an orthonormal basis $\mathcal{B}$ of the
three-dimensional Euclidean space. The basis $\mathcal{B}$ should consist of
two vectors spanning the tangent plane to the sphere at each point, together
with a third vector normal to the sphere. A natural choice for such a basis is%
\begin{equation}
\mathcal{B}\overset{\text{def}}{=}\left\{  \mathbf{r}\text{, }\frac
{\mathbf{\Omega\times r}}{\left\Vert \mathbf{\Omega\times r}\right\Vert
}\text{, }\frac{\mathbf{r\times}\left(  \mathbf{\Omega\times r}\right)
}{\left\Vert \mathbf{\Omega\times r}\right\Vert }\right\}  \text{.} \label{q3}%
\end{equation}
If we denote with $V_{P}$ the tangent space at $P$, with $P$ being a point on
the sphere, we have
\begin{equation}
V_{P}\overset{\text{def}}{=}\mathrm{Span}\left\{  \frac{\mathbf{\Omega\times
r}}{\left\Vert \mathbf{\Omega\times r}\right\Vert }\text{, }\frac
{\mathbf{r\times}\left(  \mathbf{\Omega\times r}\right)  }{\left\Vert
\mathbf{\Omega\times r}\right\Vert }\right\}  \text{.} \label{q3B}%
\end{equation}
The desired decomposition of $\mathbf{a}$ with respect to the basis
$\mathcal{B}$ in Eq. (\ref{q3}) is therefore given by%
\begin{equation}
\mathbf{a}=\left(  \mathbf{a\cdot r}\right)  \mathbf{r+}\left(  \mathbf{a\cdot
}\frac{\mathbf{\Omega\times r}}{\left\Vert \mathbf{\Omega\times r}\right\Vert
}\right)  \frac{\mathbf{\Omega\times r}}{\left\Vert \mathbf{\Omega\times
r}\right\Vert }+\left(  \mathbf{a\cdot}\frac{\mathbf{r\times}\left(
\mathbf{\Omega\times r}\right)  }{\left\Vert \mathbf{\Omega\times
r}\right\Vert }\right)  \frac{\mathbf{r\times}\left(  \mathbf{\Omega\times
r}\right)  }{\left\Vert \mathbf{\Omega\times r}\right\Vert }\text{.}
\label{tutu}%
\end{equation}
For notational convenience, we denote the basis in Eq. (\ref{q3}) by
$\mathcal{B}\overset{\text{def}}{=}\left\{  \mathbf{n}\text{, }\mathbf{T}%
\text{, }\mathbf{e}_{\mathrm{g}}\right\}  $, where the unit vectors
$\mathbf{n}$, $\mathbf{T}$, and $\mathbf{e}_{\mathrm{g}}$ are given by%
\begin{equation}
\mathbf{n}\overset{\text{def}}{=}\mathbf{r}\text{, }\mathbf{T}%
\overset{\text{def}}{=}\frac{\mathbf{\Omega\times r}}{\left\Vert
\mathbf{\Omega\times r}\right\Vert }\text{, and }\mathbf{e}_{\mathrm{g}%
}\overset{\text{def}}{=}\frac{\mathbf{r\times}\left(  \mathbf{\Omega\times
r}\right)  }{\left\Vert \mathbf{\Omega\times r}\right\Vert }\text{,}
\label{tutu2}%
\end{equation}
respectively. With this notation, the tangent space in Eq. (\ref{q3B}) is
simply $V_{P}\overset{\text{def}}{=}\mathrm{Span}\left\{  \mathbf{T}\text{,
}\mathbf{e}_{\mathrm{g}}\right\}  $, while the acceleration vector
$\mathbf{a}$ in Eq. (\ref{tutu}) can be expressed as%
\begin{equation}
\mathbf{a}=\left(  \mathbf{a\cdot n}\right)  \mathbf{n+}\left(  \mathbf{a\cdot
T}\right)  \mathbf{T}+\left(  \mathbf{a\cdot e}_{\mathrm{g}}\right)
\mathbf{e}_{\mathrm{g}}\text{.} \label{q4}%
\end{equation}
Before evaluating the components $\mathbf{a\cdot n}$, $\mathbf{a\cdot T}$, and
$\mathbf{a\cdot e}_{\mathrm{g}}$ of the acceleration vector $\mathbf{a}$ in
Eq. (\ref{q4}), it is useful to rewrite the basis basis $\mathcal{B}%
\overset{\text{def}}{=}\left\{  \mathbf{n}\text{, }\mathbf{T}\text{,
}\mathbf{e}_{\mathrm{g}}\right\}  $ in a more convenient form. First, defining
$v\overset{\text{def}}{=}\left\Vert \mathbf{\Omega\times r}\right\Vert $ and
using the Lagrange identity, $\mathbf{a}^{2}\mathbf{b}^{2}-\left(
\mathbf{a\cdot b}\right)  ^{2}=\left\Vert \mathbf{a\times b}\right\Vert ^{2}$
\cite{boas}, we obtain $v=\sqrt{\left\Vert \mathbf{\Omega}\right\Vert
^{2}-\left(  \mathbf{\Omega\cdot r}\right)  ^{2}}$. Second, employing the
vector triple-product identity, $\mathbf{a\times}\left(  \mathbf{b\times
c}\right)  =\left(  \mathbf{a\cdot c}\right)  \mathbf{b}-\left(
\mathbf{a\cdot b}\right)  \mathbf{c}$), gives $\mathbf{r\times}\left(
\mathbf{\Omega\times r}\right)  =\mathbf{\Omega-}\left(  \mathbf{\Omega\cdot
r}\right)  \mathbf{r}$. Consequently, $\mathcal{B}\overset{\text{def}%
}{=}\left\{  \mathbf{n}\text{, }\mathbf{T}\text{, }\mathbf{e}_{\mathrm{g}%
}\right\}  $ can be written as%
\begin{equation}
\mathcal{B}\overset{\text{def}}{=}\left\{  \mathbf{n}=\mathbf{r}\text{,
}\mathbf{T}=\frac{\mathbf{\Omega\times r}}{v}\text{, }\mathbf{e}_{\mathrm{g}%
}=\frac{\mathbf{\Omega-}\left(  \mathbf{\Omega\cdot r}\right)  \mathbf{r}}%
{v}\right\}  \text{.} \label{q5}%
\end{equation}
\begin{figure}[t]
\centering
\includegraphics[width=0.50\textwidth] {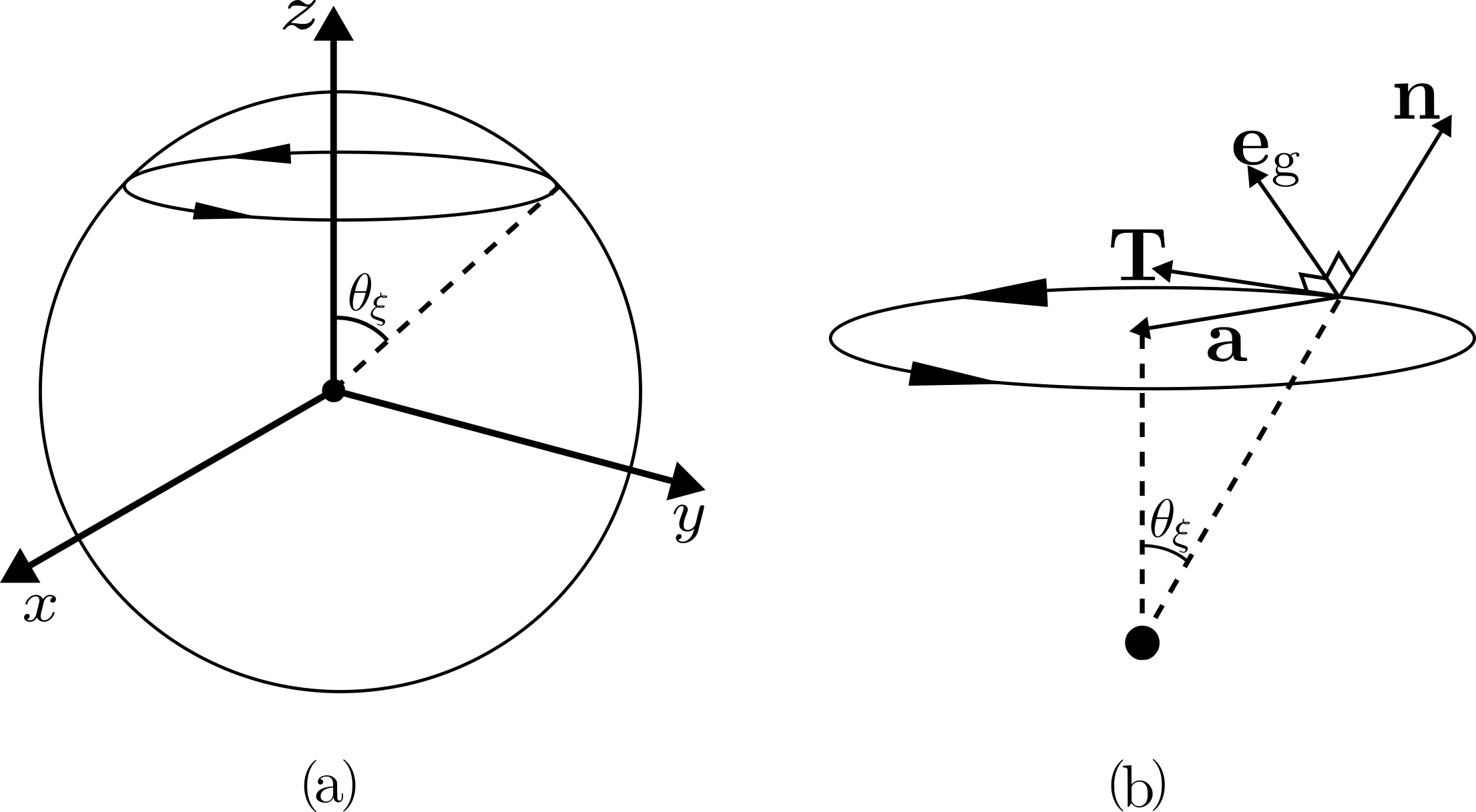}\caption{In (a), we illustrate a
circular path on the unit sphere. The circle lies at a fixed height
$z_{0}\protect\overset{\text{def}}{=}\cos\left(  \theta_{\xi}\right)  $ and
has radius $\rho\protect\overset{\text{def}}{=}\sin\left(  \theta_{\xi
}\right)  $ with $0\leq\theta_{\xi}\leq\pi$. If a particle moves along this
circle with constant speed, its acceleration points exactly toward the center
of the circle. If, instead, the speed is time-dependent, the acceleration has
both a radial (centripetal) component and a tangential component.
Consequently, in this case the acceleration does not point exactly toward the
center of the circle. In (b), assuming motion with constant speed, we
illustrate the decomposition of the acceleration, $\mathbf{a}=\left(
\mathbf{a\cdot n}\right)  \mathbf{n}+(\mathbf{a\cdot T})\mathbf{T}+\left(
\mathbf{a\cdot e}_{\mathrm{g}}\right)  \mathbf{e}_{\mathrm{g}}$, with respect
to the positively oriented orthonormal basis $\left\{  \mathbf{n}\text{,
}\mathbf{T}\text{, }\mathbf{e}_{\mathrm{g}}\right\}  $. For motion at constant
speed, the tangential component of the acceleration vanishes, so that
$\mathbf{a\cdot T}=0$. Thus, the acceleration has no component along the
direction of motion.}%
\end{figure}For a graphical visualization of the orthonormal vectors in
$\mathcal{B}$, we refer to Fig. $1$. Given the basis $\mathcal{B}$ in Eq.
(\ref{q5}), we first determine the component $\left(  \mathbf{a\cdot
n}\right)  \mathbf{n}$ of the acceleration vector $\mathbf{a}$ that is
orthogonal to the tangent space $V_{P}\overset{\text{def}}{=}\mathrm{Span}%
\left\{  \mathbf{T}\text{, }\mathbf{e}_{\mathrm{g}}\right\}  $, corresponding
to the radial component on the Bloch sphere. From Eqs. (\ref{q2}), (\ref{q4})
and (\ref{q5}), we have%
\begin{align}
\mathbf{a\cdot n}  &  =\left[  \mathbf{\dot{\Omega}\times r+}\left(
\mathbf{\Omega\cdot r}\right)  \mathbf{\Omega-}\left\Vert \mathbf{\Omega
}\right\Vert ^{2}\mathbf{r}\right]  \cdot\mathbf{n}\nonumber\\
&  =\left[  \left(  \mathbf{\Omega\cdot r}\right)  \mathbf{\Omega-}\left\Vert
\mathbf{\Omega}\right\Vert ^{2}\mathbf{r}\right]  \cdot\mathbf{n}\nonumber\\
&  =-\left[  \left\Vert \mathbf{\Omega}\right\Vert ^{2}-\left(  \mathbf{\Omega
\cdot r}\right)  ^{2}\right] \nonumber\\
&  =-v^{2}\text{,} \label{q6}%
\end{align}
Therefore, the normal acceleration vector $\mathbf{a}_{\mathrm{n}%
}\overset{\text{def}}{=}\left(  \mathbf{a\cdot n}\right)  \mathbf{n}$ becomes
\begin{equation}
\mathbf{a}_{\mathrm{n}}=\mathbf{-\left[  \left\Vert \mathbf{\Omega}\right\Vert
^{2}-\left(  \mathbf{\Omega\cdot r}\right)  ^{2}\right]  n=-}v^{2}%
\mathbf{n}\text{.} \label{cacca}%
\end{equation}
Let us focus now on the tangential acceleration vector $\mathbf{a}%
_{\mathrm{t}}\in V_{P}$ with $\mathbf{a}_{\mathrm{t}}\overset{\text{def}%
}{=}\left(  \mathbf{a\cdot T}\right)  \mathbf{T}+\left(  \mathbf{a\cdot
e}_{\mathrm{g}}\right)  \mathbf{e}_{\mathrm{g}}=\mathbf{a-a}_{\mathrm{n}}$.
Eqs. (\ref{q2}) and (\ref{q6}) lead to%
\begin{align}
\mathbf{a}_{\mathrm{t}}  &  =\mathbf{a-a}_{\mathrm{n}}\nonumber\\
&  =\left[  \mathbf{\dot{\Omega}\times r+}\left(  \mathbf{\Omega\cdot
r}\right)  \mathbf{\Omega-}\left\Vert \mathbf{\Omega}\right\Vert
^{2}\mathbf{r}\right]  -\left[  \left(  \mathbf{\Omega\cdot r}\right)
^{2}-\left\Vert \mathbf{\Omega}\right\Vert ^{2}\right]  \mathbf{r}\nonumber\\
&  =\mathbf{\dot{\Omega}\times r+}\left(  \mathbf{\Omega\cdot r}\right)
\mathbf{\Omega-}\left(  \mathbf{\Omega\cdot r}\right)  ^{2}\mathbf{r}%
\nonumber\\
&  =\mathbf{\dot{\Omega}\times r+}\left(  \mathbf{\Omega\cdot r}\right)
\left[  \mathbf{\Omega-}\left(  \mathbf{\Omega\cdot r}\right)  \mathbf{r}%
\right] \nonumber\\
&  =\mathbf{\dot{\Omega}\times r+}\left(  \mathbf{\Omega\cdot r}\right)
v\mathbf{e}_{\mathrm{g}}\text{,} \label{q6b}%
\end{align}
since Eq. (\ref{q5}) implies $\mathbf{e}_{\mathrm{g}}=\left[  \mathbf{\Omega
-}\left(  \mathbf{\Omega\cdot r}\right)  \mathbf{r}\right]  /v$. Given this
expression of $\mathbf{a}_{\mathrm{t}}$, we need to decompose the term
$\mathbf{\dot{\Omega}\times r}$ in Eq.\ (\ref{q6b}) in the basis $\left\{
\mathbf{T}\text{, }\mathbf{e}_{\mathrm{g}}\right\}  $. Therefore, we consider
the decomposition $\mathbf{\dot{\Omega}\times r=}\left[  (\mathbf{\dot{\Omega
}\times r)}\cdot\mathbf{T}\right]  \mathbf{T+}\left[  (\mathbf{\dot{\Omega
}\times r)}\cdot\mathbf{e}_{\mathrm{g}}\right]  \mathbf{e}_{\mathrm{g}}$. The
quantity $(\mathbf{\dot{\Omega}\times r)}\cdot\mathbf{T}$ represents the speed
of the quantum evolution along its trajectory on the Bloch sphere and is equal
to $\dot{v}=d(\mathbf{v\cdot T})/dt$. Using $\mathbf{T}\overset{\text{def}%
}{=}(\mathbf{\Omega\times r)/}v$ and the identity $\left(  \mathbf{a\times
b}\right)  \cdot\left(  \mathbf{c\times d}\right)  =\left(  \mathbf{a\cdot
c}\right)  \left(  \mathbf{b\cdot d}\right)  -\left(  \mathbf{a\cdot
d}\right)  \left(  \mathbf{b\cdot c}\right)  $ \cite{boas} with
$\mathbf{a=\dot{\Omega}}$, $\mathbf{b=d=r}$, and $\mathbf{c=\Omega}$, we
obtain%
\begin{equation}
\dot{v}=(\mathbf{\dot{\Omega}\times r)}\cdot\mathbf{T=}\frac{(\mathbf{\dot
{\Omega}\cdot\Omega})-(\mathbf{\dot{\Omega}\cdot r})(\mathbf{\Omega\cdot r}%
)}{v}\text{.} \label{q8}%
\end{equation}
The $(\mathbf{\dot{\Omega}\times r)}\cdot\mathbf{e}_{\mathrm{g}}$ term,
instead, can be recast by using the expression of $\mathbf{e}_{\mathrm{g}}$ in
Eq. (\ref{q5}). Noting that $\mathbf{\dot{\Omega}\times r}$ is orthogonal to
$\left(  \mathbf{\Omega\cdot r}\right)  \mathbf{r}$, we have
\begin{equation}
(\mathbf{\dot{\Omega}\times r)}\cdot\mathbf{e}_{\mathrm{g}}=\frac
{(\mathbf{\dot{\Omega}\times r)}\cdot\mathbf{\Omega}}{v}\text{.} \label{q9}%
\end{equation}
Using Eqs. (\ref{q8}) and (\ref{q9}), $\mathbf{a}_{\mathrm{t}}$ in Eq.
(\ref{q6b}) becomes%
\begin{equation}
\mathbf{a}_{\mathrm{t}}=\frac{(\mathbf{\dot{\Omega}\cdot\Omega})-(\mathbf{\dot
{\Omega}\cdot r})(\mathbf{\Omega\cdot r})}{v}\mathbf{T+}\left[  \left(
\mathbf{\Omega\cdot r}\right)  v+\frac{\mathbf{\Omega\cdot}(\mathbf{\dot
{\Omega}\times r)}}{v}\right]  \mathbf{e}_{\mathrm{g}}\text{.} \label{q10}%
\end{equation}
Finally, from $\mathbf{a}_{\mathrm{n}}$ in Eq. (\ref{cacca}) and
$\mathbf{a}_{\mathrm{t}}$ in Eq. (\ref{q10}), the acceleration $\mathbf{a}%
\overset{\text{def}}{\mathbf{=}}\mathbf{a}_{\mathrm{n}}+\mathbf{a}%
_{\mathrm{t}}$ in Eq. (\ref{q4}) with $\mathbf{a}_{\mathrm{n}}\in V_{P}%
^{\perp}\overset{\text{def}}{=}\mathrm{Span}\left\{  \mathbf{n}\right\}  $ and
$\mathbf{a}_{\mathrm{t}}\in V_{P}\overset{\text{def}}{=}\mathrm{Span}\left\{
\mathbf{T}\text{, }\mathbf{e}_{\mathrm{g}}\right\}  $ reduces to%
\begin{equation}
\mathbf{a}=\mathbf{-\left[  \left\Vert \mathbf{\Omega}\right\Vert ^{2}-\left(
\mathbf{\Omega\cdot r}\right)  ^{2}\right]  n+}\frac{(\mathbf{\dot{\Omega
}\cdot\Omega})-(\mathbf{\dot{\Omega}\cdot r})(\mathbf{\Omega\cdot r})}%
{v}\mathbf{T+}\left[  \left(  \mathbf{\Omega\cdot r}\right)  v+\frac
{\mathbf{\Omega\cdot}(\mathbf{\dot{\Omega}\times r)}}{v}\right]
\mathbf{e}_{\mathrm{g}}\text{.} \label{q11}%
\end{equation}
Eq. (\ref{q11}) is our first main result. Interestingly, using $v^{2}%
=\left\Vert \mathbf{\Omega}\right\Vert ^{2}-\left(  \mathbf{\Omega\cdot
r}\right)  ^{2}$ and Eq. (\ref{q8}), the acceleration $\mathbf{a}$ in Eq.
(\ref{q11}) can be conveniently recast as%
\begin{equation}
\mathbf{a}=\dot{v}\mathbf{T+}v^{2}\left\{  \left[  \frac{\mathbf{\Omega\cdot
r}}{\sqrt{\left\Vert \mathbf{\Omega}\right\Vert ^{2}-\left(  \mathbf{\Omega
\cdot r}\right)  ^{2}}}+\frac{\mathbf{\Omega\cdot}(\mathbf{\dot{\Omega}\times
r)}}{\left[  \left\Vert \mathbf{\Omega}\right\Vert ^{2}-\left(  \mathbf{\Omega
\cdot r}\right)  ^{2}\right]  ^{\frac{3}{2}}}\right]  \mathbf{e}_{\mathrm{g}%
}-\mathbf{n}\right\}  \text{.} \label{q12}%
\end{equation}
In classical differential geometry \cite{carmo16,abate06}, the acceleration of
a curve constrained to a surface embedded in three-dimensional space admits
the canonical decomposition%
\begin{equation}
\mathbf{a}=\dot{v}\mathbf{T+}v^{2}\left(  \kappa_{\mathrm{g}}\mathbf{e}%
_{\mathrm{g}}+\kappa_{\mathrm{n}}\mathbf{n}\right)  \text{,} \label{q13}%
\end{equation}
where $\kappa_{\mathrm{g}}$ and $\kappa_{\mathrm{n}}$ denote, respectively,
the geodesic and normal curvatures of the curve on the surface. In Eq.
(\ref{q13}), $\dot{v}$ denotes the speed along the trajectory, $\mathbf{T}$ is
the unit tangent to the curve, and $\mathbf{e}_{\mathrm{g}}$ is the unit
vector tangent to the surface and orthogonal to $\mathbf{T}$. The geodesic
curvature $\kappa_{\mathrm{g}}$ characterizes the bending of the trajectory
within the surface, whereas the normal curvature $\kappa_{\mathrm{n}}$
quantifies the bending of the surface itself in the direction of motion.
Finally, $\mathbf{n}$ denotes the unit normal to the surface, corresponding to
the radial direction for a sphere. Accordingly, the term $v^{2}\kappa
_{\mathrm{n}}\mathbf{n}$ is normal to the sphere and represents the
centripetal acceleration directed toward its center, while\textbf{ }%
$v^{2}\kappa_{\mathrm{g}}\mathbf{e}_{\mathrm{g}}$ is tangent to the sphere and
describes the bending of the trajectory within the surface. Together with the
tangential acceleration $\dot{v}\mathbf{T}$, the latter constitutes the
angular acceleration within the sphere. Indeed, by expressing the acceleration
$\mathbf{a}$ in the usual spherical-coordinate basis $(\hat{r}$, $\hat{\theta
}$, $\hat{\varphi})$, one can make the following identifications $v^{2}%
\kappa_{\mathrm{n}}\mathbf{n\leftrightarrow}\left(  \mathbf{a\cdot}\hat
{r}\right)  \hat{r}$ and $\dot{v}\mathbf{T+}v^{2}\kappa_{\mathrm{g}}%
\mathbf{e}_{\mathrm{g}}\leftrightarrow(\mathbf{a\cdot}\hat{\theta})\hat
{\theta}+(\mathbf{a\cdot}\hat{\varphi})\hat{\varphi}$. Finally, by equating
Eqs. (\ref{q12}) and (\ref{q13}), we obtain the corresponding expressions for
the geodesic and normal curvatures:%
\begin{equation}
\kappa_{\mathrm{g}}=\kappa_{\mathrm{g}}(\mathbf{r}\text{, }\mathbf{\Omega
}\text{, }\mathbf{\dot{\Omega})}\overset{\text{def}}{=}\frac{\mathbf{\Omega
\cdot r}}{\sqrt{\left\Vert \mathbf{\Omega}\right\Vert ^{2}-\left(
\mathbf{\Omega\cdot r}\right)  ^{2}}}+\frac{\mathbf{\Omega\cdot}%
(\mathbf{\dot{\Omega}\times r)}}{\left[  \left\Vert \mathbf{\Omega}\right\Vert
^{2}-\left(  \mathbf{\Omega\cdot r}\right)  ^{2}\right]  ^{\frac{3}{2}}%
}\text{,} \label{q14}%
\end{equation}
and $\kappa_{\mathrm{n}}=-1$, respectively. Thus, the normal curvature
$\kappa_{\mathrm{n}}$ of the Bloch sphere is constant, as expected for a unit
sphere, whereas the geodesic curvature $\kappa_{\mathrm{g}}$ depends
explicitly on the instantaneous state $\mathbf{r}$, the angular-velocity
vector $\mathbf{\Omega}$, and its time-derivative $\mathbf{\dot{\Omega}}$.
Note that $\kappa_{\mathrm{n}}=-1<0$, since the unit normal to the sphere is
chosen to be outward. Eq. (\ref{q14}) constitutes our second main result,
obtained from the differential-geometric decomposition of the acceleration
within the Feynman-Vernon-Hellwarth Bloch-vector formalism. For the interested
reader, the quantum-mechanical analogues of $\mathbf{a}$ in Eq. (\ref{q13})
and $\kappa_{\mathrm{g}}$ in Eq. (\ref{q14}) are discussed in Appendix A. With
this point established, we now proceed to the next section.

\section{Curvature of Quantum Evolutions as Geodesic Curvature}

In this section, we demonstrate that the geodesic curvature $\kappa
_{\mathrm{g}}^{2}(\mathbf{r}$, $\mathbf{\Omega}$, $\mathbf{\dot{\Omega})}$
introduced in the previous section coincides with the curvature coefficient
$\kappa_{\mathrm{AC}}^{2}(\mathbf{r}$, $\mathbf{\Omega}$, $\mathbf{\dot
{\Omega})}$ originally defined for quantum evolutions in Refs.
\cite{alsing24A,alsing24B,cafaropra25}.

To begin, let us calculate $\kappa_{\mathrm{g}}^{2}(\mathbf{r}$,
$\mathbf{\Omega}$, $\mathbf{\dot{\Omega})}$ from $\kappa_{\mathrm{g}%
}(\mathbf{r}$, $\mathbf{\Omega}$, $\mathbf{\dot{\Omega})}$ in Eq.
(\ref{q14}).\ After some algebra, use of the scalar triple-product cyclic
symmetry $\mathbf{a\cdot}\left(  \mathbf{b\times c}\right)  =\mathbf{c\cdot
}\left(  \mathbf{a\times b}\right)  =\mathbf{b\cdot}\left(  \mathbf{c\times
a}\right)  $ with $\mathbf{a=\Omega}$, $\mathbf{b=\dot{\Omega}}$, and
$\mathbf{c=\Omega}$ yields \cite{boas},
\begin{equation}
\kappa_{\mathrm{g}}^{2}(\mathbf{r}\text{, }\mathbf{\Omega}\text{,
}\mathbf{\dot{\Omega})}=\frac{\left(  \mathbf{\Omega\cdot r}\right)  ^{2}%
}{\left\Vert \mathbf{\Omega}\right\Vert ^{2}-\left(  \mathbf{\Omega\cdot
r}\right)  ^{2}}+2\frac{\left(  \mathbf{\Omega\cdot r}\right)  \left[
\mathbf{\Omega\cdot}(\mathbf{\dot{\Omega}\times r)}\right]  }{\left[
\left\Vert \mathbf{\Omega}\right\Vert ^{2}-\left(  \mathbf{\Omega\cdot
r}\right)  ^{2}\right]  ^{2}}+\frac{\left[  \mathbf{r\cdot}(\mathbf{\Omega
\times\dot{\Omega})}\right]  ^{2}}{\left[  \left\Vert \mathbf{\Omega
}\right\Vert ^{2}-\left(  \mathbf{\Omega\cdot r}\right)  ^{2}\right]  ^{3}%
}\text{.} \label{joe2}%
\end{equation}
In Refs. \cite{alsing24A,alsing24B,cafaropra25}, the authors consider quantum
evolutions generated by a time-dependent Hamiltonian of the form
$\mathrm{H}(t)\overset{\text{def}}{=}\mathbf{h}(t)\cdot
\mathbf{\boldsymbol{\sigma}}$. Within Feynman's geometrical formulation of the
Schr\"{o}dinger equation, this Hamiltonian leads to the equation of motion
$\mathbf{\dot{a}}=2\mathbf{h\times a}$, where $\mathbf{a}$ denotes the unit
Bloch vector. Within this context, the curvature coefficient of a quantum
evolution for a two-level system can be expressed as%
\begin{equation}
\kappa_{\mathrm{AC}}^{2}(\mathbf{a}\text{, }\mathbf{h}\text{, }\mathbf{\dot
{h})}=4\frac{\left(  \mathbf{a\cdot h}\right)  ^{2}}{\mathbf{h}^{2}-\left(
\mathbf{a\cdot h}\right)  ^{2}}+\left\{  \frac{\left[  \left(  \mathbf{h}%
^{2}\right)  (\mathbf{\dot{h}}^{2})-\left(  \mathbf{h\cdot\dot{h}}\right)
^{2}\right]  -\left[  \left(  \mathbf{a\cdot\dot{h}}\right)  \mathbf{h-}%
\left(  \mathbf{a\cdot h}\right)  \mathbf{\dot{h}}\right]  ^{2}}{\left[
\mathbf{h}^{2}-\left(  \mathbf{a\cdot h}\right)  ^{2}\right]  ^{3}}%
+4\frac{\left(  \mathbf{a\cdot h}\right)  \left[  \mathbf{a\cdot}\left(
\mathbf{h\times\dot{h}}\right)  \right]  }{\left[  \mathbf{h}^{2}-\left(
\mathbf{a\cdot h}\right)  ^{2}\right]  ^{2}}\right\}  \text{.} \label{J2B}%
\end{equation}
Upon identifying $\mathbf{r\leftrightarrow a}$, $\mathbf{\Omega}%
/2\leftrightarrow\mathbf{h}$, and keeping $\hslash=1$, $\kappa_{\mathrm{AC}%
}^{2}(\mathbf{a}$, $\mathbf{h}$, $\mathbf{\dot{h})}$ in Eq. (\ref{J2B})
reduces to%
\begin{equation}
\kappa_{\mathrm{AC}}^{2}(\mathbf{r}\text{, }\mathbf{\Omega}\text{,
}\mathbf{\dot{\Omega})}=4\frac{\left(  \mathbf{\Omega\cdot r}\right)  ^{2}%
}{\left\Vert \mathbf{\Omega}\right\Vert ^{2}-\left(  \mathbf{\Omega\cdot
r}\right)  ^{2}}+8\frac{\left(  \mathbf{\Omega\cdot r}\right)  \left[
\mathbf{r\cdot(\Omega\times\dot{\Omega})}\right]  }{\left[  \left\Vert
\mathbf{\Omega}\right\Vert ^{2}-\left(  \mathbf{\Omega\cdot r}\right)
^{2}\right]  ^{2}}+4\frac{\left[  \mathbf{\Omega}^{2}\mathbf{\dot{\Omega}}%
^{2}-(\mathbf{\Omega\cdot\dot{\Omega})}^{2}\right]  -\left[  (\mathbf{\dot
{\Omega}\cdot r)\Omega-}\left(  \mathbf{\Omega\cdot r}\right)  \mathbf{\dot
{\Omega}}\right]  ^{2}}{\left[  \left\Vert \mathbf{\Omega}\right\Vert
^{2}-\left(  \mathbf{\Omega\cdot r}\right)  ^{2}\right]  ^{3}}\text{.}
\label{joe3}%
\end{equation}
In what follows, we employ standard vector algebra identities to demonstrate
that the curvature coefficient $\kappa_{\mathrm{AC}}^{2}(\mathbf{r}$,
$\mathbf{\Omega}$, $\mathbf{\dot{\Omega})}$ in Eq. (\ref{joe3}) is equal to
four times the geodesic curvature $\kappa_{\mathrm{g}}^{2}(\mathbf{r}$,
$\mathbf{\Omega}$, $\mathbf{\dot{\Omega})}$ in Eq. (\ref{joe2}). The origin
and geometric significance of this factor of four will be clarified below.
First, using the scalar triple-product cyclic symmetry, $\mathbf{r\cdot
(\Omega\times\dot{\Omega})}$ in the second term of the right-hand-side of Eq.
(\ref{joe3}) can be rewritten as
\begin{equation}
\mathbf{r\cdot(\Omega\times\dot{\Omega})}=\mathbf{\dot{\Omega}\cdot}\left(
\mathbf{r\times\Omega}\right)  =\mathbf{\Omega\cdot}(\mathbf{\dot{\Omega
}\times r)}\text{.} \label{joe4}%
\end{equation}
Second, employing the Lagrange vector identity, $\mathbf{\Omega}%
^{2}\mathbf{\dot{\Omega}}^{2}-(\mathbf{\Omega\cdot\dot{\Omega})}^{2}$ in the
third term of the right-hand-side of Eq. (\ref{joe3}) can be expressed as
$\left\Vert \mathbf{\Omega\times\dot{\Omega}}\right\Vert ^{2}$. Third, making
use of the vector triple-product identity, the quantity $(\mathbf{\dot{\Omega
}\cdot r)\Omega-}\left(  \mathbf{\Omega\cdot r}\right)  \mathbf{\dot{\Omega}}$
in the third term of the right-hand-side of Eq. (\ref{joe3}) reduces to
$\left\Vert \mathbf{r\times(\Omega\times\dot{\Omega})}\right\Vert ^{2}$.
Therefore, we have%
\begin{equation}
\left[  \mathbf{\Omega}^{2}\mathbf{\dot{\Omega}}^{2}-(\mathbf{\Omega\cdot
\dot{\Omega})}^{2}\right]  -\left[  (\mathbf{\dot{\Omega}\cdot r)\Omega
-}\left(  \mathbf{\Omega\cdot r}\right)  \mathbf{\dot{\Omega}}\right]
^{2}=\left\Vert \mathbf{\Omega\times\dot{\Omega}}\right\Vert ^{2}-\left\Vert
\mathbf{r\times(\Omega\times\dot{\Omega})}\right\Vert \text{.} \label{joe3AA}%
\end{equation}
Fourth, observe that if $\mathbf{w}$ is a vector and $\mathbf{r}$ a unit
vector, $\mathbf{w=}\left(  \mathbf{w\cdot r}\right)  \mathbf{r+}\left[
\mathbf{w-}\left(  \mathbf{w\cdot r}\right)  \mathbf{r}\right]  $ and
$\left\Vert \mathbf{w}\right\Vert ^{2}=\left(  \mathbf{w\cdot r}\right)
^{2}+\left\Vert \mathbf{w\times r}\right\Vert ^{2}$. Therefore, taking
$\mathbf{w=\Omega\times\dot{\Omega}}$, the right-hand-side of Eq.
(\ref{joe3AA}) reduces to
\begin{equation}
\left\Vert \mathbf{\Omega\times\dot{\Omega}}\right\Vert ^{2}-\left\Vert
\mathbf{r\times(\Omega\times\dot{\Omega})}\right\Vert =\left[  \mathbf{r\cdot
}(\mathbf{\Omega\times\dot{\Omega})}\right]  ^{2}\text{.} \label{joe3AAA}%
\end{equation}
Therefore, combining Eqs. (\ref{joe3AA}) and (\ref{joe3AAA}), we arrive at%
\begin{equation}
\left[  \mathbf{\Omega}^{2}\mathbf{\dot{\Omega}}^{2}-(\mathbf{\Omega\cdot
\dot{\Omega})}^{2}\right]  -\left[  (\mathbf{\dot{\Omega}\cdot r)\Omega
-}\left(  \mathbf{\Omega\cdot r}\right)  \mathbf{\dot{\Omega}}\right]
^{2}=\left[  \mathbf{r\cdot}(\mathbf{\Omega\times\dot{\Omega})}\right]
^{2}\text{.} \label{joe5}%
\end{equation}
Employing Eqs. (\ref{joe4}) and (\ref{joe5}), $\kappa_{\mathrm{AC}}%
^{2}(\mathbf{r}$, $\mathbf{\Omega}$, $\mathbf{\dot{\Omega})}$ in Eq.
(\ref{joe3}) becomes%
\begin{equation}
\kappa_{\mathrm{AC}}^{2}(\mathbf{r}\text{, }\mathbf{\Omega}\text{,
}\mathbf{\dot{\Omega})}=4\frac{\left(  \mathbf{\Omega\cdot r}\right)  ^{2}%
}{\left\Vert \mathbf{\Omega}\right\Vert ^{2}-\left(  \mathbf{\Omega\cdot
r}\right)  ^{2}}+8\frac{\left(  \mathbf{\Omega\cdot r}\right)  \left[
\mathbf{\Omega\cdot}(\mathbf{\dot{\Omega}\times r)}\right]  }{\left[
\left\Vert \mathbf{\Omega}\right\Vert ^{2}-\left(  \mathbf{\Omega\cdot
r}\right)  ^{2}\right]  ^{2}}+4\frac{\left[  \mathbf{r\cdot}(\mathbf{\Omega
\times\dot{\Omega})}\right]  ^{2}}{\left[  \left\Vert \mathbf{\Omega
}\right\Vert ^{2}-\left(  \mathbf{\Omega\cdot r}\right)  ^{2}\right]  ^{3}%
}\text{.} \label{joe6}%
\end{equation}
Finally, comparing $\kappa_{\mathrm{AC}}^{2}(\mathbf{r}$, $\mathbf{\Omega}$,
$\mathbf{\dot{\Omega})}$ in Eq. (\ref{joe6}) with $\kappa_{\mathrm{g}}%
^{2}(\mathbf{r}$, $\mathbf{\Omega}$, $\mathbf{\dot{\Omega})}$ in Eq.
(\ref{joe2}), we have $\kappa_{\mathrm{g}}^{2}(\mathbf{r}$, $\mathbf{\Omega}$,
$\mathbf{\dot{\Omega})=(}1/4\mathbf{)}\kappa_{\mathrm{AC}}^{2}(\mathbf{r}$,
$\mathbf{\Omega}$, $\mathbf{\dot{\Omega})}$. What is the origin of this factor
of $1/4$? \ 

The Fubini-Study metric $ds_{\mathrm{FS}}^{2}$ and the ordinary Euclidean
metric on the unit Bloch sphere, $ds_{\mathrm{sphere}}^{2}$, differ only by an
overall constant scale factor. Indeed, using the standard Bloch-sphere
representation of a quantum state in terms of the spherical angles $\theta$
and $\varphi$, the Euclidean line element is $ds_{\mathrm{sphere}}^{2}%
=d\theta^{2}+\sin^{2}(\theta)d\varphi^{2}$, whereas the Fubini--Study line
element can be written as $ds_{\mathrm{FS}}^{2}=(\xi^{2}/4)\left[  d\theta
^{2}+\sin^{2}(\theta)d\varphi^{2}\right]  $. Here $\xi$ is an overall constant
and real scale factor. Thus, denoting the Bloch vector by $\mathbf{r}$,
$ds_{\mathrm{sphere}}^{2}\overset{\text{def}}{=}d\mathbf{r\cdot}d\mathbf{r}$.
Moreover, given that \cite{CQG}
\begin{equation}
ds_{\mathrm{FS}}^{2}\overset{\text{def}}{=}\xi^{2}\left[  \left\langle
\dot{\psi}\left\vert \dot{\psi}\right.  \right\rangle -\left\vert \left\langle
\dot{\psi}\left\vert \psi\right.  \right\rangle \right\vert ^{2}\right]
dt^{2}\text{,}%
\end{equation}
where $\left\vert \dot{\psi}\right\rangle \overset{\text{def}}{=}\partial
_{t}\left\vert \psi\left(  t\right)  \right\rangle $ and $\left\vert
\psi\left(  t\right)  \right\rangle $ satisfies the Schr\"{o}dinger evolution
equation, the Fubini-Study line element can be expressed in terms of the
instantaneous energy uncertainty $\Delta E\overset{\text{def}}{=}\left[
\left\langle \mathrm{H}^{2}\right\rangle -\left\langle \mathrm{H}\right\rangle
^{2}\right]  ^{1/2}$ as $ds_{\mathrm{FS}}^{2}=\xi^{2}\left[  \left(  \Delta
E\right)  /\hslash\right]  ^{2}dt^{2}=v_{\mathrm{H}}^{2}dt^{2}$ where
$v_{\mathrm{H}}\overset{\text{def}}{=}ds_{\mathrm{FS}}/dt$ is the
corresponding speed of quantum evolution. For $\xi=1$, the speed of quantum
evolution is therefore $v_{\mathrm{H}}=(\Delta E)/\hslash$ and
$ds_{\mathrm{FS}}^{2}=(1/4)ds_{\mathrm{sphere}}^{2}$. Alternatively, for
$\xi=2$, $v_{\mathrm{H}}=2\left[  (\Delta E)/\hslash\right]  $ and
$ds_{\mathrm{FS}}^{2}=ds_{\mathrm{sphere}}^{2}$. Thus, the choice of $\xi$
amounts to a constant rescaling of the Fubini-Study metric and,
correspondingly, of the associated quantum-evolution speed.

In the geometric formulation of the Schr\"{o}dinger equation, we introduced
the Euclidean speed on the unit Bloch sphere as
\begin{equation}
v\overset{\text{def}}{=}\left\Vert \mathbf{\dot{r}}\right\Vert =\left\Vert
\mathbf{\Omega\times r}\right\Vert =\sqrt{\left\Vert \mathbf{\Omega
}\right\Vert ^{2}-\left(  \mathbf{\Omega\cdot r}\right)  ^{2}}\text{.}
\label{CS}%
\end{equation}
However, following Refs. \cite{alsing24A, alsing24B}, the speed $v_{\mathrm{H}%
}$ of quantum evolution in projective Hilbert space that emerges from
\textrm{H}$\left(  t\right)  \overset{\text{def}}{=}$ $(\hslash
/2)\mathbf{\Omega}\left(  t\right)  \cdot\mathbf{\boldsymbol{\sigma}}$ with
respect to the state $\rho\left(  t\right)  \overset{\text{def}}{=}%
(1/2)\left(  \mathbf{1+r\cdot\boldsymbol{\sigma}}\right)  $ equals $v/2$.
Indeed, keeping $\hslash=1$, a straightforward calculation based upon the
algebra of Pauli matrices yields%
\begin{equation}
v_{\mathrm{H}}=\Delta E=\sigma_{\mathrm{H}}\overset{\text{def}}{=}\left[
\mathrm{tr}\left(  \rho\mathrm{H}^{2}\right)  -\left[  \mathrm{tr}\left(
\rho\mathrm{H}\right)  \right]  ^{2}\right]  ^{1/2}=\frac{\sqrt{\left\Vert
\mathbf{\Omega}\right\Vert ^{2}-\left(  \mathbf{\Omega\cdot r}\right)  ^{2}}%
}{2}\text{.} \label{QS}%
\end{equation}
Therefore, since the Fubini-Study line element $ds_{\mathrm{FS}}%
^{2}=v_{\mathrm{H}}^{2}dt^{2}$ is four times smaller than the Euclidean line
element $ds_{\mathrm{sphere}}^{2}=v^{2}dt^{2}$ on the unit Bloch sphere, the
relation $\kappa_{\mathrm{AC}}^{2}(\mathbf{r}$, $\mathbf{\Omega}$,
$\mathbf{\dot{\Omega})}=4\kappa_{\mathrm{g}}^{2}(\mathbf{r}$, $\mathbf{\Omega
}$, $\mathbf{\dot{\Omega})}$ is precisely what one expects from the scaling
properties of curvature under a uniform rescaling of the metric. Indeed, since
$ds_{\mathrm{sphere}}^{2}=4ds_{\mathrm{FS}}^{2}$, the Euclidean metric assigns
a length scale twice as large as the Fubini-Study metric. Since curvature
measures the rate of change of the tangent direction per unit length, a
uniform rescaling of lengths by a factor of two reduces the curvature by the
same factor, namely $\kappa_{\mathrm{g}}=(1/2)\kappa_{\mathrm{AC}}$. Thus, the
factor of four does not reflect any additional dynamical effect; rather, it
arises solely from the different normalization of the two metrics. The same
geometric bending is measured with respect to length scales that differ by a
factor of two, and hence the corresponding curvature squared differs by a
factor of four.

For an illustrative example showing that the geodesic curvature of a circle on
a sphere at fixed height above the equator coincides with that of a quantum
evolution along a circle at the same height on the unit Bloch sphere, for a
classical sphere of radius $R=1/2$, see Appendix B. With this final
observation, we now turn to our concluding remarks.

\section{Conclusion}

In this paper, we established a direct geometric connection between the
three-dimensional Feynman-Vernon-Hellwarth representation of two-level quantum
dynamics and the intrinsic curvature of quantum evolutions in projective
Hilbert space. By viewing the Bloch vector $\mathbf{r}$ as a curve constrained
to the unit sphere, we have decomposed its acceleration $\mathbf{a=\ddot{r}}$
into three mutually orthogonal contributions (Eq. (\ref{q11})): a tangential
component associated with changes in the instantaneous speed, a
geodesic-normal component describing the bending of the trajectory within the
sphere, and a surface-normal component associated with the curvature of the
sphere itself. This decomposition provides a transparent
differential-geometric interpretation of the dynamics generated by a general
time-dependent Hamiltonian \textrm{H}$(t)\overset{\text{def}}{=}%
(\hslash/2)\mathbf{\Omega}\left(  t\right)  \cdot\mathbf{\boldsymbol{\sigma}}%
$. The resulting expression for the geodesic curvature $\kappa_{\mathrm{g}%
}^{2}(\mathbf{r}$, $\mathbf{\Omega}$, $\mathbf{\dot{\Omega})}$ depends
explicitly on the instantaneous Bloch vector $\mathbf{r}$, the effective
angular-velocity vector $\mathbf{\Omega}$, and its time derivative
$\mathbf{\dot{\Omega}}$ (Eq. (\ref{q14})). In this sense, the geodesic
curvature provides a local measure of how the direction of quantum motion
changes within the state-space surface. In particular, the appearance of
$\mathbf{\dot{\Omega}}$ shows explicitly how temporal changes in the
Hamiltonian contribute to the bending of the quantum trajectory. The normal
curvature, by contrast, is fixed by the geometry of the unit Bloch sphere and
is therefore independent of the details of the Hamiltonian.

We have then demonstrated that the geodesic curvature $\kappa_{\mathrm{g}}%
^{2}$ obtained from the Bloch-sphere construction is not merely an analogy
with classical differential geometry. When the Hamiltonian and Bloch-vector
conventions are matched appropriately, the curvature coefficient
$\kappa_{\mathrm{AC}}^{2}$ (Eq. (\ref{J2B})) previously introduced for quantum
evolutions in projective Hilbert space satisfies $\kappa_{\mathrm{AC}}%
^{2}=4\kappa_{\mathrm{g}}^{2}$. Thus, the two descriptions encode the same
underlying bending of the quantum trajectory. The factor of four has a purely
geometric origin: the Fubini-Study metric and the Euclidean metric of the unit
Bloch sphere differ by a constant scale factor. Consequently, the
corresponding curvature coefficients differ according to the standard scaling
behavior of curvature under a uniform rescaling of lengths. No additional
dynamical effect is associated with this factor.

In summary, our main results can be outlined as follows:

\medskip

\begin{enumerate}
\item[{[i]}] We established the equivalence between the
Feynman-Vernon-Hellwarth curvature $\kappa_{\mathrm{g}}^{2}(\mathbf{r}$,
$\mathbf{\Omega}$, $\mathbf{\dot{\Omega})}$ and the curvature $\kappa
_{\mathrm{AC}}^{2}(\mathbf{r}$, $\mathbf{\Omega}$, $\mathbf{\dot{\Omega})}$
defined directly from Schr\"{o}dinger dynamics, providing a geometric
realization of quantum-evolution curvature on the Bloch sphere.

\item[{[ii]}] We clarified the connection between projective-state-space
geometry and Hamiltonian dynamics, showing that curvature $\kappa_{\mathrm{g}%
}^{2}(\mathbf{r}$, $\mathbf{\Omega}$, $\mathbf{\dot{\Omega})}$ captures both
the geometric bending of the trajectory and its underlying quantum dynamics
specified by the equation $\mathbf{\dot{r}=\Omega\times r}$.

\item[{[iii]}] We provided a geometric framework for distinguishing changes in
the speed and direction of quantum evolution, particularly relevant to
nonstationary dynamics.
\end{enumerate}

\medskip

Inspired by the derivation of Eq. (\ref{q11}), Appendix A presents a similar
decomposition for the covariant acceleration (Eq. (\ref{covacc})) of a
non-affinely parametrized, yet parallel-transported, quantum state in
projective Hilbert space. Interestingly, this decomposition also provides an
alternative way to show that $\kappa_{\mathrm{AC}}^{2}$ plays precisely the
role of the quantum-mechanical analogue of geodesic curvature in classical
differential geometry (Eq. (\ref{covacc1})). Finally, an example illustrating
the relationship between $\kappa_{\mathrm{g}}^{2}$ (Eq. (\ref{be28})) and
$\kappa_{\mathrm{AC}}^{2}$ (Eq. (\ref{be31})) is presented in Appendix B.

\medskip

The present analysis also suggests several directions for further
investigation. In particular, it would be interesting to examine whether
analogous acceleration and curvature decompositions can be formulated for
higher-dimensional quantum systems, where the simple embedding of the
pure-state manifold into a three-dimensional Euclidean space is no longer
available \cite{krammer08,kurzy11,gamel16,xie20,siewert21}. Another natural
direction is to investigate how the geometric quantities identified here are
related to other quantifiers of quantum dynamical behavior, including
quantities based on geodesic efficiency \cite{anandan90}, speed efficiency
\cite{uzdin12}, and information geometric complexity measures \cite{leo25}.
Such extensions may help clarify the role of curvature as a local descriptor
of quantum dynamics and its possible connection to operational measures of the
efficiency and complexity of quantum evolution.

\medskip

Although a two-level system represents the simplest quantum system,
higher-dimensional quantum systems can often be effectively described by a
two-level model when their relevant dynamics are dominated by two quantum
states, while the influence of the remaining states is negligible or can be
incorporated into an effective description. This approximation is valid when
the selected states are sufficiently well isolated in energy or selectively
coupled by external fields, such that the reduced model accurately captures
the physical behavior of interest. Indeed, this approach was recently employed
to perform a direct measurement of the quantum geometric metric tensor in
solids in Ref. \cite{kim25}.

\medskip

Although our work focuses on the Fubini-Study quantum metric, the above
mentioned quantum geometric tensor characterizes the local geometry of a
family of quantum states in parameter space, encoding both their
distinguishability and geometric phase structure \cite{gao26}. Its real part
defines the Fubini-Study quantum metric, which quantifies the infinitesimal
distance between neighboring quantum states and their sensitivity to
variations in the system's parameters. Its imaginary part is proportional to
the Berry curvature, which characterizes the geometric structure of the
quantum-state manifold and governs the geometric phase accumulated around
closed loops in parameter space. Thus, while the quantum metric quantifies the
local distinguishability of quantum states, the Berry curvature captures their
geometric phase structure and is closely connected to the topological
properties of quantum systems. Together, these quantities provide
complementary geometric insights that play a central role in quantum dynamics,
condensed matter physics, and the characterization of topological phases. The
growing recognition of the quantum metric's importance \cite{huang26} places
our work within this active and evolving field of research.

\medskip

As mentioned earlier, the curvature of a quantum evolution may provide a
physically meaningful geometric characterization of the dynamics generated by
a time-dependent Hamiltonian, complementary to quantities such as the
instantaneous quantum speed, path length, and quantum speed limits. In
particular, curvature quantifies changes in the direction of the quantum
velocity and therefore contains dynamical information that is not captured by
the speed alone. This may be relevant to the analysis and optimization of
quantum-control protocols, including the implementation of quantum gates,
where the temporal variation of the Hamiltonian determines both the speed and
the geometry of the resulting trajectory in quantum state space
\cite{nielsen06B,pastorello17,impens25,barnes26,goll26}. In this context,
curvature could serve as a geometric diagnostic of strongly nonadiabatic or
rapidly redirected evolutions and, together with acceleration bounds
\cite{H2,AC,pati,CB,cafaro26}, provide constraints on physically realizable
control protocols. The framework may also be relevant to quantum sensing and
metrology \cite{herb24,wilson26}, where time-dependent driving and the
geometry of quantum-state trajectories influence the accumulation and
accessibility of information. More generally, relating curvature to the
underlying Hamiltonian and to experimentally reconstructible Bloch-vector
dynamics could provide a geometric route to characterizing, comparing, and
ultimately optimizing quantum evolutions in quantum technologies. We leave
these questions for future investigation

\begin{acknowledgments}
C.C. is grateful to the Griffiss Institute (Rome-NY) and to the United States
Air Force Research Laboratory (AFRL) Visiting Faculty Research Program (VFRP)
for providing support for this work. J.S. acknowledges support from the AFRL.
Any opinions, findings and conclusions or recommendations expressed in this
material are those of the authors and do not necessarily reflect the views of
the AFRL.
\end{acknowledgments}

\pagebreak

\appendix

\section{Quantum analogues of $\mathbf{a}$ in Eq. (\ref{q13}) and
$\kappa_{\mathrm{g}}$ in Eq. (\ref{q14})}

In this appendix, we discuss the relation between quantum-mechanical covariant
acceleration and curvature coefficients. In particular, inspired by our
geometric formulation of the Schr\"{o}dinger equation, we derive the
quantum-mechanical analogues of $\mathbf{a}$ in Eq. (\ref{q13}) and
$\kappa_{\mathrm{g}}$ in Eq. (\ref{q14}).

\medskip

In Refs. \cite{alsing24A,alsing24B}, the curvature coefficient $\kappa
_{\mathrm{AC}}^{2}\left(  s\right)  $ of a quantum evolution we defined as
\begin{equation}
\kappa_{\mathrm{AC}}^{2}\left(  s\right)  =\left\Vert \mathrm{D}^{2}\left\vert
\Psi\left(  s\right)  \right\rangle \right\Vert ^{2}\text{.} \label{ACOK}%
\end{equation}
In Eq. (\ref{ACOK}), $\mathrm{D}\overset{\text{def}}{=}\mathrm{P}_{\perp
}\partial_{s}$ is the covariant derivative, whereas $s$ is the arc length
parameter. Thus, $\kappa_{\mathrm{AC}}^{2}\left(  s\right)  $ is the squared
magnitude of the second covariant derivative of the parallel-transported unit
state vector $\left\vert \Psi\left(  s\right)  \right\rangle $ along the
affinely parametrized curve $\gamma\left(  s\right)  :s\mapsto\left\vert
\Psi\left(  s\right)  \right\rangle $. In particular, $\kappa_{\mathrm{AC}%
}^{2}\left(  s\right)  $ vanishes when $\gamma\left(  s\right)  $ is a
geodesic in projective Hilbert space. We emphasize, however, that neither
affine parametrization nor parallel transport is required to define covariant
acceleration on projective Hilbert space \cite{mukunda93}. Parallel transport
is a gauge condition imposed on the first derivative of the state vector
$\left\vert \psi\right\rangle $ being parallel transported along the curve
$\gamma\left(  t\right)  :t\mapsto\left\vert \psi(t)\right\rangle $. For a
general gauge, the acceleration may contain additional gauge-dependent terms,
which are removed by the projection defining the covariant derivative. Indeed,
even when the parallel-transport condition is not satisfied, $\left\langle
\psi\left\vert \partial_{t}\psi\right.  \right\rangle $ $=\left\langle
\psi\left\vert \dot{\psi}\right.  \right\rangle \neq0$, one still has
$\left\langle \psi\left\vert \mathrm{D}_{t}\psi\right.  \right\rangle =0$.
Here $\mathrm{D}_{t}\overset{\text{def}}{=}\mathrm{P}_{\perp}\partial
_{t}=\left(  \mathbf{1+}\left\vert \psi\right\rangle \left\langle
\psi\right\vert \right)  \partial_{t}$, \ and $\mathbf{1}$ denotes the
identity operator. This prescription, defined by the projector $\mathrm{P}%
_{\perp}$, provides the geometric realization of the Levi-Civita connection on
projective Hilbert space. For completeness, note that $\mathrm{P}_{\perp
}\partial_{t}=\mathrm{P}_{\perp}\mathrm{D}_{t}$ since $\mathrm{P}_{\perp}%
^{2}=\mathrm{P}_{\perp}$. A non-affine parametrization, on the other hand,
introduces an additional tangential (i.e., longitudinal) component into the
covariant acceleration. This non-affine contribution is proportional to
$\ddot{s}\overset{\text{def}}{=}\partial_{t}^{2}s(t)$, where $s=s\left(
t\right)  $ is the arc-length parameter, which provides an affine
parametrization of the curve.

Let us denote by $\left\vert A\right\rangle \overset{\text{def}}{=}%
\mathrm{D}_{t}^{2}\left\vert \psi\right\rangle $ the covariant acceleration of
the evolving state in projective Hilbert space. A straightforward calculation
yields%
\begin{equation}
\left\vert A\right\rangle =\left\vert \ddot{\psi}\right\rangle -\left\langle
\psi\left\vert \dot{\psi}\right.  \right\rangle \left\vert \dot{\psi
}\right\rangle +\left[  \left\langle \psi\left\vert \dot{\psi}\right.
\right\rangle ^{2}-\left\langle \psi\left\vert \ddot{\psi}\right.
\right\rangle \right]  \left\vert \psi\right\rangle \text{.} \label{cof1}%
\end{equation}
By construction, the covariant acceleration is horizontal, and therefore
orthogonal to the state vector, $\left\langle \psi\left\vert A\right.
\right\rangle =0$. Eq. (\ref{cof1}) is completely general: its validity does
not require the state vector to satisfy a parallel-transport condition, nor
does it rely on an affine parametrization of the evolution. In particular, any
effects associated with a non-affine choice of parameter are already contained
in the covariant acceleration itself. Assume now that the state $\left\vert
\psi\right\rangle $ is parallel transported, so that $\left\langle
\psi\left\vert \dot{\psi}\right.  \right\rangle =0$. In this case, Eq.
(\ref{cof1}) reduces to $\left\vert A\right\rangle =\left\vert \ddot{\psi
}\right\rangle -\left\langle \psi\left\vert \ddot{\psi}\right.  \right\rangle
\left\vert \psi\right\rangle =\left(  \mathbf{1-}\left\vert \psi\right\rangle
\left\langle \psi\right\vert \right)  \left\vert \ddot{\psi}\right\rangle
=\mathrm{P}_{\bot}\left\vert \ddot{\psi}\right\rangle $. Thus, in the
parallel-transport gauge, the covariant acceleration becomes%
\begin{equation}
\left\vert A\right\rangle =\mathrm{P}_{\bot}\left\vert \ddot{\psi
}\right\rangle \text{.} \label{cof2}%
\end{equation}
Let us now additionally consider a non-affine parametrization of the state. In
\ this case $\mathrm{D}_{t}\left\vert \psi\right\rangle =\left\vert \dot{\psi
}\right\rangle $, so that the speed $v$ with $\dot{v}\neq0$ is such that
$v^{2}\overset{\text{def}}{=}\left\langle \mathrm{D}_{t}\psi\left\vert
\mathrm{D}_{t}\psi\right.  \right\rangle =\left\langle \dot{\psi}\left\vert
\dot{\psi}\right.  \right\rangle $. Hence, the unit tangent vector $\left\vert
T\right\rangle $ given by%
\begin{equation}
\left\vert T\right\rangle \overset{\text{def}}{=}\frac{\mathrm{D}%
_{t}\left\vert \psi\right\rangle }{\sqrt{\left\langle \mathrm{D}_{t}%
\psi\left\vert \mathrm{D}_{t}\psi\right.  \right\rangle }}=\frac
{\mathrm{D}_{t}\left\vert \psi\right\rangle }{v}=\frac{\left\vert \dot{\psi
}\right\rangle }{v}\text{,} \label{unitT}%
\end{equation}
is such that $\left\vert \dot{\psi}\right\rangle =v\left\vert T\right\rangle $
with $\left\langle \psi\left\vert T\right.  \right\rangle =0$ and $\left\vert
\ddot{\psi}\right\rangle =\dot{v}\left\vert T\right\rangle $ $+v\left\vert
\dot{T}\right\rangle $. Therefore, the covariant acceleration $\left\vert
A\right\rangle $ in Eq. (\ref{cof2}) reduces to%
\begin{equation}
\left\vert A\right\rangle =\dot{v}\left\vert T\right\rangle +v\mathrm{P}%
_{\bot}\left\vert \dot{T}\right\rangle \text{.} \label{cof3}%
\end{equation}
From $\left\langle \psi\left\vert T\right.  \right\rangle =0$, we have
$\left\langle \dot{\psi}\left\vert T\right.  \right\rangle +\left\langle
\psi\left\vert \dot{T}\right.  \right\rangle =0$. Then, $\left\langle
\psi\left\vert \dot{T}\right.  \right\rangle =-\left\langle \dot{\psi
}\left\vert T\right.  \right\rangle =-v$ since $\left\vert \dot{\psi
}\right\rangle =v\left\vert T\right\rangle $ from Eq. (\ref{unitT}).
Therefore, $\left\vert A\right\rangle $ in Eq. (\ref{cof3}) equals%
\begin{equation}
\left\vert A\right\rangle =\dot{v}\left\vert T\right\rangle +v\left\vert
\dot{T}\right\rangle +v^{2}\left\vert \psi\right\rangle \text{.} \label{cof4a}%
\end{equation}
A straightforward calculation shows that the vector $v\left\vert \dot
{T}\right\rangle +v^{2}\left\vert \psi\right\rangle $ is orthogonal to both
$\left\vert \psi\right\rangle $ and $\left\vert T\right\rangle $. Moreover,
since the covariant acceleration $\left\vert A\right\rangle $ is orthogonal to
$\left\vert \psi\right\rangle $ by construction, the decomposition above
implies that $\left\vert \dot{T}\right\rangle $ must, in general, have a
nonzero overlap with $\left\vert \psi\right\rangle $. Therefore, consider
$\left\vert \dot{T}\right\rangle $ recast as%
\begin{align}
\left\vert \dot{T}\right\rangle  &  =\mathbf{1}\left\vert \dot{T}\right\rangle
=\left(  \mathbf{1-}\mathrm{P}_{\bot}\right)  \left\vert \dot{T}\right\rangle
+\mathrm{P}_{\bot}\left\vert \dot{T}\right\rangle \nonumber\\
&  =\left\langle \psi\left\vert \dot{T}\right.  \right\rangle \left\vert
\psi\right\rangle +\mathrm{P}_{\bot}\left\vert \dot{T}\right\rangle
=-v\left\vert \psi\right\rangle +\mathrm{P}_{\bot}\left\vert \dot
{T}\right\rangle \nonumber\\
&  =-v\left\vert \psi\right\rangle +v\mathrm{P}_{\bot}\left\vert T^{\prime
}\right\rangle \nonumber\\
&  =-v\left\vert \psi\right\rangle +v\kappa_{\mathrm{FS}}\left(  s\right)
\left\vert N\right\rangle \text{,} \label{resqu0}%
\end{align}
that is,%
\begin{equation}
\left\vert \dot{T}\right\rangle =-v\left\vert \psi\right\rangle +v\kappa
_{\mathrm{FS}}\left(  s\right)  \left\vert N\right\rangle \text{.}
\label{resqu1}%
\end{equation}
In Eq. (\ref{resqu0}), $\left\vert \dot{T}\right\rangle \overset{\text{def}%
}{=}\partial_{t}\left\vert T\right\rangle $, $\left\vert T^{\prime
}\right\rangle \overset{\text{def}}{=}\partial_{s}\left\vert T\right\rangle $,
and $\left\vert N\right\rangle $ is the unit vector orthogonal to both
$\left\vert \psi\right\rangle $ and $\left\vert T\right\rangle $ given by%
\begin{equation}
\left\vert N\right\rangle \overset{\text{def}}{=}\frac{\mathrm{P}_{\bot
}\left\vert T^{\prime}\right\rangle }{\left\Vert \mathrm{P}_{\bot}\left\vert
T^{\prime}\right\rangle \right\Vert }=\frac{\mathrm{P}_{\bot}\left\vert
T^{\prime}\right\rangle }{\kappa_{\mathrm{FS}}}\text{.} \label{resqu2}%
\end{equation}
Finally, $\kappa_{\mathrm{FS}}^{2}$ is the Fubini-Study curvature coefficient
(squared) defined as
\begin{equation}
\kappa_{\mathrm{FS}}^{2}\overset{\text{def}}{=}\left\Vert \mathrm{P}_{\bot
}\left\vert T^{\prime}\right\rangle \right\Vert ^{2} \label{FSOK}%
\end{equation}
As we shall verify shortly, $\kappa_{\mathrm{FS}}^{2}$ coincides with the
coefficient $\kappa_{\mathrm{AC}}^{2}$ introduced in Eq. (\ref{ACOK}). Thus,
combining Eqs. (\ref{cof4a}), (\ref{resqu1}), and (\ref{resqu2}), we obtain
the following decomposition of the covariant acceleration in projective
Hilbert space for a parallel-transported state with a non-affine
parametrization:%
\begin{equation}
\left\vert A\right\rangle =\dot{v}\left\vert T\right\rangle +v^{2}%
\kappa_{\mathrm{FS}}\left\vert N\right\rangle \text{.} \label{covacc}%
\end{equation}
We observe that $\kappa_{\mathrm{FS}}^{2}$ in Eq. (\ref{FSOK}) equals
$\kappa_{\mathrm{AC}}^{2}$ in Eq. (\ref{ACOK}). Indeed, manipulating Eq.
(\ref{FSOK}) and setting $\mathrm{D}_{s}\overset{\text{def}}{=}v^{-1}%
\mathrm{D}_{t}$, we have
\begin{align}
\kappa_{\mathrm{FS}}^{2}  &  =\left\Vert \mathrm{P}_{\bot}\left\vert
T^{\prime}\right\rangle \right\Vert ^{2}\nonumber\\
&  =\left\Vert \mathrm{P}_{\bot}\mathrm{D}_{s}\left\vert T\right\rangle
\right\Vert ^{2}\nonumber\\
&  =\left\Vert \mathrm{P}_{\bot}\partial_{s}\left\vert T\right\rangle
\right\Vert ^{2}\nonumber\\
&  =\left\Vert \mathrm{D}\left\vert T(s)\right\rangle \right\Vert
^{2}\nonumber\\
&  =\kappa_{\mathrm{AC}}^{2}\text{,} \label{covacc1}%
\end{align}
that is, $\kappa_{\mathrm{FS}}^{2}=\kappa_{\mathrm{AC}}^{2}$. Therefore, our
main results in this appendix are:
\begin{equation}
\left\vert A\right\rangle =\dot{v}\left\vert T\right\rangle +v^{2}%
\kappa_{\mathrm{FS}}\left\vert N\right\rangle \text{, }\left\Vert \left\vert
A\right\rangle \right\Vert ^{2}=\dot{v}^{2}+v^{4}\kappa_{\mathrm{FS}}%
^{2}\text{, and }\kappa_{\mathrm{FS}}^{2}=\kappa_{\mathrm{AC}}^{2}\text{.}%
\end{equation}
As a side note, observe that the covariant acceleration $\mathrm{D}_{t}%
^{2}\left\vert \psi\right\rangle $ is the tangential (Levi-Civita)
acceleration on the projective manifold. It measures \emph{intrinsic}
acceleration in projective Hilbert space. A qubit can have zero covariant
acceleration and, simultaneously, exhibit the usual centripetal acceleration
of its Bloch vector. This latter is an \emph{extrinsic} effect of viewing $%
\mathbb{C}
P^{1}$ as an embedded sphere in $%
\mathbb{R}
^{3}$. Lastly, if, in addition to parallel transport, we also impose affine
parametrization, then $\dot{v}=0$. Consequently, $\left\vert A\right\rangle
=v^{2}\kappa_{\mathrm{FS}}\left\vert N\right\rangle $, $\left\Vert \left\vert
A\right\rangle \right\Vert ^{2}=v^{4}\kappa_{\mathrm{FS}}^{2}$. If we further
choose a unit-speed parametrization, $v=1$, these expressions reduce to
\begin{equation}
\left\vert A\right\rangle =\kappa_{\mathrm{FS}}\left\vert N\right\rangle
\text{, }\left\Vert \left\vert A\right\rangle \right\Vert ^{2}=\kappa
_{\mathrm{FS}}^{2}\text{, and }\kappa_{\mathrm{FS}}^{2}=\kappa_{\mathrm{AC}%
}^{2}\text{.}%
\end{equation}
This completes our discussion of the covariant acceleration $\left\vert
A\right\rangle $ and its relation to the Fubini--Study curvature coefficient
$\kappa_{\mathrm{FS}}$.

\section{Illustrative example}

In this appendix, we show that the geodesic curvature of a circle on a sphere
at a fixed height above the equator coincides with the curvature of a quantum
evolution whose trajectory is a circle on the unit Bloch sphere at the same
height (see Fig. $1$), provided that the radius of the classical sphere is
$R=1/2$.

\subsection{Classical scenario}

Let us calculate the geodesic curvature of a circle obtained by intersecting a
sphere of radius $R$ defined by the relation $x^{2}+y^{2}+z^{2}=R^{2}$ with a
plane specified by the condition $z=R\cos\left(  \theta_{\xi}\right)  $, with
$\theta_{\xi}$ being a fixed angle in the interval $\left[  0\text{, }%
\pi\right]  $. The parametrization of the points on the circle can be obtained
by solving the system of equations given by the relations $x^{2}+y^{2}%
+z^{2}=R^{2}$ and $z=R\cos\left(  \theta_{\xi}\right)  $. From some simple
algebraic manipulations, we arrive at $x^{2}+y^{2}=R^{2}-z^{2}=R^{2}-R^{2}%
\cos^{2}\left(  \theta_{\xi}\right)  =R^{2}\sin^{2}\left(  \theta_{\xi
}\right)  $. Therefore, the circle has radius $\rho=R\sin(\theta_{\xi})$ and
the angular parametrization of its points located at $\left\{  \mathbf{r}%
\right\}  $ is given by%
\begin{align}
\mathbf{r}  &  =\left(  \rho\cos(\varphi)\text{, }\rho\sin(\varphi)\text{,
}R\cos(\theta_{\xi})\right) \nonumber\\
&  =(R\sin\left(  \theta_{\xi}\right)  \cos(\varphi)\text{, }R\sin\left(
\theta_{\xi}\right)  \sin(\varphi)\text{, }R\cos\left(  \theta_{\xi}\right)
)\text{.} \label{be20}%
\end{align}
For a circle of radius $\rho$, the arc length $s$ equals $\rho\varphi$.
Therefore, the angle $\varphi$ in Eq. (\ref{be20}) can be rewritten as
\begin{equation}
\varphi=\frac{s}{\rho}=\frac{s}{R\sin(\theta_{\xi})}\text{.} \label{be21}%
\end{equation}
Using Eq. (\ref{be21}), the vector position $\mathbf{r}$ in Eq. (\ref{be20})
can be recast as%
\begin{equation}
\mathbf{r}\left(  s\right)  =\left(  R\sin\left(  \theta_{\xi}\right)
\cos(\frac{s}{R\sin(\theta_{\xi})})\text{, }R\sin\left(  \theta_{\xi}\right)
\sin(\frac{s}{R\sin(\theta_{\xi})})\text{, }R\cos\left(  \theta_{\xi}\right)
\right)  \text{.} \label{www}%
\end{equation}
For notational convenience, we introduce the variable $u\overset{\text{def}%
}{=}s/\rho=s/\left[  R\sin(\theta_{\xi})\right]  $. Then, $\mathbf{r}\left(
s\right)  $ in Eq. (\ref{www}) becomes%
\begin{equation}
\mathbf{r}\left(  s\right)  =\left(  \rho\cos(u)\text{, }\rho\sin(u)\text{,
}R\cos\left(  \theta_{\xi}\right)  \right)  \text{.} \label{be23}%
\end{equation}
From $\mathbf{r}\left(  s\right)  $ in\ Eq. (\ref{be23}), the acceleration
vector $\mathbf{a}$ becomes%
\begin{equation}
\mathbf{a}\overset{\text{def}}{\mathbf{=}}\frac{d^{2}\mathbf{r}\left(
s\right)  }{ds^{2}}=-\frac{\cos(u)}{\rho}\hat{x}-\frac{\sin(u)}{\rho}\hat
{y}=\left(  -\frac{\cos(u)}{\rho}\text{, }-\frac{\sin(u)}{\rho}\text{,
}0\right)  \text{.} \label{be24}%
\end{equation}
As a side remark, note that the velocity vector is equal to $\mathbf{v}%
\overset{\text{def}}{\mathbf{=}}d\mathbf{r/}ds=\left(  -\sin\left(  u\right)
\text{, }\cos(u)\text{, }0\right)  $ with $v\overset{\text{def}}{\mathbf{=}%
}\sqrt{\mathbf{v\cdot v}}=1$. Let us now decompose the acceleration vector
$\mathbf{a}$ in Eq. (\ref{be24}) in terms of the orthonormal set of vectors
$\left\{  \mathbf{n}\text{, }\mathbf{T}\text{, }\mathbf{e}_{\mathrm{g}%
}\right\}  $. We have,%
\begin{equation}
\mathbf{a}=\mathbf{(a\cdot T})\mathbf{T}+\mathbf{(a\cdot n})\mathbf{n}%
+\mathbf{(a\cdot e}_{\mathrm{g}})\mathbf{e}_{\mathrm{g}}\text{.} \label{be25}%
\end{equation}
In our case, we have%
\begin{align}
\mathbf{n}\overset{\text{def}}{=}\frac{\mathbf{r}}{R}  &  =\left(  \sin
(\theta_{\xi})\cos(u)\text{, }\sin(\theta_{\xi})\sin(u)\text{, }\cos
(\theta_{\xi})\right)  \text{,}\nonumber\\
\mathbf{T}\overset{\text{def}}{=}\left\Vert \frac{d\mathbf{r}\left(  s\right)
}{ds}\right\Vert ^{-1}\frac{d\mathbf{r}\left(  s\right)  }{ds}  &  =\left(
-\sin(u)\text{, }\cos\left(  u\right)  \text{, }0\right)  \text{,}\nonumber\\
\mathbf{e}_{\mathrm{g}}\overset{\text{def}}{=}\mathbf{n}\times\mathbf{T}  &
=\left(  -\cos(\theta_{\xi})\cos(u)\text{, }-\cos(\theta_{\xi})\sin(u)\text{,
}\sin(\theta_{\xi})\right)  \text{.} \label{be26}%
\end{align}
Using Eqs. (\ref{be25}) and (\ref{be26}), we note that $\mathbf{a\cdot
a=(a\cdot T})^{2}+\mathbf{(a\cdot n})^{2}+\mathbf{(a\cdot e}_{\mathrm{g}}%
)^{2}=\mathbf{(a\cdot n})^{2}+\mathbf{(a\cdot e}_{\mathrm{g}})^{2}$ leads to%
\begin{equation}
\frac{1}{\rho^{2}}=\frac{1}{R^{2}}+\kappa_{\mathrm{g}}^{2}\text{.}
\label{be27}%
\end{equation}
After some algebra, we obtain from Eq. (\ref{be27}) that the squared geodesic
curvature coefficient $\kappa_{\mathrm{g}}^{2}$ of the circle at
$z=R\cos\left(  \theta_{\xi}\right)  $ on a sphere of radius $R$ is%
\begin{equation}
\kappa_{\mathrm{g}}^{2}\left(  \theta_{\xi}\right)  =\frac{1}{R^{2}}\cot
^{2}(\theta_{\xi})\text{.} \label{be28}%
\end{equation}

The geodesic curvature of a latitude circle on a sphere depends inversely on
the sphere's radius. For a circle at polar angle $\theta_{\xi}$ on a sphere of
radius $R$, one has $\kappa_{\mathrm{geo}}=\cot\left(  \theta_{\xi}\right)
/R$. Thus, when the radius is reduced from $R$ to $R/2$, the geodesic
curvature increases by a factor of two, while its square increases by a factor
of four. For later use, we recall that the line element on the surface of a
sphere of radius $R$, expressed in spherical coordinates, equals
$ds_{\mathrm{sphere}}^{2}=R^{2}\left[  d\theta^{2}+\sin^{2}(\theta
)d\varphi^{2}\right]  $. In particular, if $R=1/2$, $\kappa_{\mathrm{g}}%
^{2}\left(  \theta_{\xi}\right)  =4\cot^{2}(\theta_{\xi})$.

\subsection{Quantum scenario}

To find the quantum mechanical analogue of $\kappa_{\mathrm{g}}^{2}\left(
\theta_{\xi}\right)  $ in\ Eq. (\ref{be28}), let us consider the evolution
under the stationary Hamiltonian \textrm{H}$\overset{\text{def}}{=}E\sigma
_{z}$ with $E\geq0$ of the initial state
\begin{equation}
\left\vert A\right\rangle \overset{\text{def}}{=}\cos\left(  \frac{\theta
_{\xi}}{2}\right)  \left\vert 0\right\rangle -i\sin\left(  \frac{\theta_{\xi}%
}{2}\right)  \left\vert 1\right\rangle \text{.}%
\end{equation}
The curvature coefficient $\kappa_{\mathrm{AC}}^{2}$ of this quantum evolution
can be expressed as \cite{alsing24A},%
\begin{equation}
\kappa_{\mathrm{AC}}^{2}\overset{\text{def}}{=}\frac{\left\langle \left(
\mathrm{H}-\left\langle \mathrm{H}\right\rangle \right)  ^{4}\right\rangle
-\left\langle \left(  \mathrm{H}-\left\langle \mathrm{H}\right\rangle \right)
^{2}\right\rangle ^{2}}{\left\langle \left(  \mathrm{H}-\left\langle
\mathrm{H}\right\rangle \right)  ^{2}\right\rangle ^{2}}\text{.} \label{be29}%
\end{equation}
In our example, we note that $\left\langle \mathrm{H}\right\rangle
=E\cos(\theta_{\xi})$. Therefore, $\mathrm{H}-\left\langle \mathrm{H}%
\right\rangle =\mathrm{H}-\left\langle \mathrm{H}\right\rangle \mathbf{1}$ is
equal to
\begin{equation}
\mathrm{H}-\left\langle \mathrm{H}\right\rangle \mathbf{1=}\left(
\begin{array}
[c]{cc}%
E\left[  1-\cos\left(  \theta_{\xi}\right)  \right]  & 0\\
0 & -E\left[  1+\cos\left(  \theta_{\xi}\right)  \right]
\end{array}
\right)  \text{.} \label{be30}%
\end{equation}
Substituting Eq. (\ref{be30}) into Eq. (\ref{be29}), we arrive at%
\begin{equation}
\kappa_{\mathrm{AC}}^{2}\left(  \theta_{\xi}\right)  =4\frac{1-\cos\left(
4\theta_{\xi}\right)  }{3+\cos\left(  4\theta_{\xi}\right)  -4\cos\left(
2\theta_{\xi}\right)  }=4\frac{\cos^{2}(\theta_{\xi})}{\sin^{2}(\theta_{\xi}%
)}=4\cot^{2}\left(  \theta_{\xi}\right)  \text{,}%
\end{equation}
that is,%
\begin{equation}
\kappa_{\mathrm{AC}}^{2}\left(  \theta_{\xi}\right)  =4\cot^{2}\left(
\theta_{\xi}\right)  \text{.} \label{be31}%
\end{equation}
Interestingly, $\kappa_{\mathrm{AC}}^{2}\left(  \theta_{\xi}\right)  $ in Eq.
(\ref{be31}) can also be found by noting that%
\begin{equation}
\kappa_{\mathrm{AC}}^{2}\left(  \mathbf{r}\text{, }\mathbf{\Omega}\right)
=4\frac{(\mathbf{r}\cdot\text{ }\mathbf{\Omega)}^{2}}{\mathbf{\Omega}%
^{2}-(\mathbf{r}\cdot\text{ }\mathbf{\Omega)}^{2}}=4\cot^{2}\left(
\theta_{\xi}\right)  \text{.} \label{be32}%
\end{equation}
In Eq. (\ref{be32}), $\mathbf{\Omega}\overset{\text{def}}{\mathbf{=}}E$
$\hat{z}$, whereas the Bloch vector $\mathbf{r}$ equals
\begin{equation}
\mathbf{r}=\left(  \sin\left(  \theta_{\xi}\right)  \sin\left(  \frac
{2E}{\hslash}t\right)  \text{, }-\sin\left(  \theta_{\xi}\right)  \cos\left(
\frac{2E}{\hslash}t\right)  \text{, }\cos\left(  \theta_{\xi}\right)  \right)
\text{.}%
\end{equation}
Therefore, we see that setting $R=1/2$, $\kappa_{\mathrm{g}}^{2}\left(
\theta_{\xi}\right)  $ in Eq. (\ref{be28}) equals $\kappa_{\mathrm{AC}}%
^{2}\left(  \theta_{\xi}\right)  $ in Eq. (\ref{be31}). The appearance of
$R=1/2$ is not accidental: it reflects the factor of $1/2$ relating the
natural projective-Hilbert-space Fubini-Study metric of a qubit to the
unit-Bloch-sphere metric $ds_{\mathrm{sphere}}^{2}=d\theta^{2}+\sin^{2}%
(\theta)d\varphi^{2}$. Indeed, although the Bloch sphere is conventionally
taken to have radius $1$, the quantum-state geometry associated with the
Fubini-Study metric for a qubit is effectively a sphere of radius $1/2$. In
particular, the standard pure-state Fubini-Study line element is given by
$ds_{\mathrm{FS}}^{2}\overset{\text{def}}{=}(1/4)\left[  d\theta^{2}+\sin
^{2}(\theta)d\varphi^{2}\right]  $. As a final remark, we note that the speed
of quantum evolution, defined in terms of the energy uncertainty $\Delta E$,
is given by $v\overset{\text{def}}{=}(1/\hslash)\Delta E=(1/\hslash
)E\sin(\theta_{\xi})$. In general, $v$ is not equal to unity. However, one can
adjust the energy scale $E$ in the Hamiltonian according to the location of
the circular trajectory, specified by the polar angle $\theta_{\xi}$, so that
the evolution proceeds with unit (angular) speed. For a given $\theta_{\xi}$,
this is achieved by choosing $E=E\left(  \theta_{\xi}\right)  =\hslash/\left[
\sin(\theta_{\xi})\right]  $. With this final observation, we conclude our discussion.

\bigskip

\bigskip

\bigskip

\end{document}